\documentclass[a4paper,11pt]{article}
\usepackage{jheppub} 
\usepackage[normalem]{ulem}
\usepackage{comment}
\usepackage{lineno,ulem}

\title{\boldmath Thermodynamic consistency of parameterized black holes}

\author[a]{Vedant Vaibhav Bhatt,}
\author[b,1]{Che-Yu Chen\note{Corresponding author.},}
\author[c,d]{Chiang-Mei Chen}
\author[e,f]{and Nobuyoshi Ohta}
\affiliation[a]{Department of Physics, Indian Institute of Science Education and Research (IISER),\\Tirupati, Tirupati 517619, India}
\affiliation[b]{RIKEN iTHEMS, Wako, Saitama 351-0198, Japan}
\affiliation[c]{Department of Physics, National Central University, Zhongli, Taoyuan 320317, Taiwan}
\affiliation[d]{Center for High Energy and High Field Physics (CHiP), National Central University,\\Zhongli, Taoyuan 320317, Taiwan}
\affiliation[e]{Nambu Yoichiro Institute of Theoretical and Experimental Physics (NITEP), \\ Osaka Metropolitan University, Osaka 558-8585, Japan}
\affiliation[f]{Department of Physics and Astronomy, Kwansei Gakuin University,\\Sanda, Hyogo 669-1330, Japan}

\emailAdd{b97202056@gmail.com}

\abstract{We investigate the thermodynamic consistency of parameterized non-Kerr black holes, focusing on the integrability of the black-hole entropy derived from the first law of thermodynamics. As a representative example, we consider the Johannsen--Psaltis metric, whose deviations from the Kerr spacetime are characterized by a couple of extra deformation functions, and derive the consistency condition for these functions, taking proper account of the dependence of the horizon radius on the mass and angular momentum. We analyze several classes of solutions, including those whose entropy is a function of horizon area, and the corresponding constraints on the deformation functions. We further formulate the general local solution of the consistency condition, demonstrating that the entropy and one of the deformation functions can be freely specified, while the remaining deformation functions are determined algebraically at the horizon. This formulation also admits consistent solutions with entropy that is not a function of horizon area. Finally, we extend the analysis to more general stationary and axisymmetric spacetimes that break the Carter symmetry. We find that the constraints imposed by thermodynamic consistency depend on how the symmetry is broken: in one class of deformations, the entropy integrability condition does not constrain the deformation functions, whereas in another class, horizon regularity and the zeroth law lead to additional restrictions before entropy integrability is imposed to constrain some, but not all, of the remaining deformation functions. Our results establish thermodynamic consistency as an independent criterion for assessing parameterized deviations from the Kerr geometry.}

\begin{document}
\preprint{NITEP 288, RIKEN-iTHEMS-Report-26}
\maketitle
\flushbottom

\section{Introduction}
\label{sec.intro}

The thermodynamic properties of black holes provide important insights into the interplay between gravity, quantum theory, and statistical mechanics. In particular, the laws of black-hole mechanics establish a close analogy between the dynamics of black holes and the laws of thermodynamics, with the surface gravity and horizon area playing the roles of temperature and entropy, respectively~\cite{Bardeen:1973gs, Wald:1999vt}. In general relativity, this correspondence is realized through the first law of black-hole thermodynamics, which relates variations of the mass, angular momentum, and entropy of a stationary black hole. The consistency of this thermodynamic description is closely connected to the geometrical and dynamical properties of the underlying spacetime.

Recent developments in gravitational-wave astronomy~\cite{LIGOScientific:2025hdt, LIGOScientific:2026sit} and black-hole imaging~\cite{EventHorizonTelescope:2019dse, EventHorizonTelescope:2022wkp} have stimulated considerable interest in testing the Kerr hypothesis~\cite{Bambi:2011mj, Barack:2018yly}, according to which astrophysical black holes are described by the Kerr solution of general relativity~\cite{Kerr:1963ud}. Although the Kerr metric provides an excellent theoretical framework for describing rotating black holes, possible deviations from the Kerr geometry may arise in modified theories of gravity~\cite{Yunes:2009hc, Pani:2011gy, Kleihaus:2011tg, Moffat:2014aja, Kleihaus:2015aje, Charmousis:2019vnf}, from additional fields~\cite{Herdeiro:2014goa, Maselli:2015yva, Herdeiro:2016tmi, Delgado:2020rev,BenAchour:2020fgy, Anson:2020trg}, or from effective descriptions of strong gravitational fields~\cite{Modesto:2005zm, Modesto:2010rv, Reuter:2010xb, Brahma:2020eos}. A useful approach to investigating such possibilities is to introduce parameterized non-Kerr metrics, in which the deviations from the Kerr geometry are characterized by a set of independent functions or parameters~\cite{Glampedakis:2005cf, Vigeland:2011ji, Johannsen:2011dh, Johannsen:2013szh, Cardoso:2014rha, Cardoso:2015xtj, Konoplya:2016jvv, Ghasemi-Nodehi:2016wao, Carson:2020dez, Chen:2020aix, BenAchour:2025uzp}. Among these constructions, the Johannsen–Psaltis (JP) metric provides a widely used parameterization of stationary and axisymmetric deviations from the Kerr spacetime~\cite{Johannsen:2011dh, Johannsen:2013szh}. Such parameterized metrics have been extensively employed in studies of black hole observables and in tests of the Kerr hypothesis~\cite{Johannsen:2013vgc,Johannsen:2015mdd, Bambi:2016sac, Johannsen:2016uoh, Cao:2017kdq, Tripathi:2018lhx, Tripathi:2019bya, Abdikamalov:2020oci, Bambi:2020jpe, Tripathi:2020yts, Shaikh:2021yux, Younsi:2021dxe, Vagnozzi:2022moj, Shaikh:2022ivr, Staelens:2023jgr, Kumar:2024utz}.

However, a fundamental issue concerning these parameterized geometries has not received sufficient attention: whether an arbitrarily prescribed non-Kerr metric admits a thermodynamically consistent description. In particular, even if the metric possesses a regular Killing horizon at which its angular velocity and surface gravity can be defined, it does not necessarily follow that the first law of black-hole thermodynamics can be integrated to yield a well-defined entropy. For a two-parameter family of rotating black holes, the first law defines a differential one-form on the parameter space spanned by the mass and angular momentum. The existence of a state function representing the entropy requires this one-form to be exact. This integrability requirement provides a nontrivial consistency condition on the spacetime geometry.

The purpose of this paper is to investigate systematically how the integrability of black-hole entropy constrains parameterized non-Kerr spacetimes. We first focus on the JP metric~\cite{Johannsen:2011dh, Johannsen:2013szh}, whose deviations from the Kerr geometry are characterized by three radial deformation functions, $A_1(r), A_2(r)$, and $A_5(r)$, together with an additional function $f(r)$. Assuming that the mass and angular momentum are given by $E=M$ and $J=Ma$, respectively, we derive the general integrability condition imposed by the first law, treating $M$ and $a$ as independent thermodynamic variables. An important point is that the horizon radius is itself a function of these variables, and therefore the appropriate total derivatives along the horizon must be used when evaluating the integrability condition.

We first examine several restricted classes of solutions to this condition. In particular, we distinguish between solutions for which the entropy is a function of the horizon area and those for which it depends on additional black hole parameters. We show that the area-dependent entropy imposes the condition $A_1 = A_2$ at the horizon, together with the requirement that $A_1/\sqrt{A_5}$ be a function of the horizon area. The usual Bekenstein–Hawking area law is recovered as a special case (see Subsec.~\ref{entropyarea}). On the other hand, the integrability condition also admits solutions with entropy that is not solely determined by the horizon area. These results demonstrate that thermodynamic consistency does not, by itself, imply the area law.

We then derive the general local solution of the integrability condition without imposing a particular functional form on the deformation functions. By reformulating the condition as a divergence-free equation on the two-dimensional black hole parameter space, we show that the solution can be characterized by two independent functions: the entropy $S(M,a)$ and the function $A_5(M,a)$. Once these two functions are specified, the remaining deformation functions $A_1$ and $A_2$, evaluated at the horizon, are determined algebraically. This formulation makes explicit the functional freedom allowed by thermodynamic integrability and provides a systematic way of constructing thermodynamically consistent parameterized black holes. It also clarifies the relation between the general solution and the more restricted classes of solutions obtained by imposing particular assumptions on the deformation functions.

An additional question concerns the role of spacetime symmetries in thermodynamic consistency. The Kerr geometry possesses the Carter symmetry~\cite{Carter:1968rr}, associated with a nontrivial rank-two Killing tensor, which ensures the separability of the geodesic equations and the integrability of particle motion. Although this hidden symmetry is preserved in the standard JP construction, more general stationary and axisymmetric metrics can break it. It is therefore natural to ask whether the thermodynamic integrability condition imposes restrictions on the deformations responsible for breaking the Carter symmetry.

To address this question, we consider a general stationary and axisymmetric metric written in a form that makes the separability structure of the Kerr geometry explicit~\cite{Benenti:1979erw, Papadopoulos:2018nvd}. We investigate two distinct ways of breaking the Carter symmetry by introducing additional coordinate dependence into the metric functions. We find that the thermodynamic consequences depend crucially on how the symmetry is broken. In one class of deformations, the breaking of the Carter symmetry does not affect the integrability condition for entropy. In another class, where the radial deformation functions acquire explicit angular dependence, the regularity of the curvature at the horizon and the zeroth law of black-hole thermodynamics impose additional restrictions on the deformation functions. The integrability of entropy then yields further constraints on the remaining functions. Thus, thermodynamic consistency provides an independent criterion for restricting non-Kerr geometries, even when the hidden symmetry responsible for geodesic separability is absent.

Our results establish that the existence of a well-defined black-hole entropy is a nontrivial requirement on parameterized non-Kerr geometries. In particular, the first law does not uniquely determine the metric, nor does it necessarily enforce the area law or the Carter symmetry. Rather, it constrains specific combinations of the deformation functions, and the nature of these constraints depends on the structure of the underlying parameterization. This observation is relevant to the construction and interpretation of phenomenological non-Kerr black hole metrics, since thermodynamic consistency should be taken into account independently of the requirements of asymptotic flatness and horizon regularity.

The paper is organized as follows. In Sec.~\ref{sec.spacetime}, we introduce the JP metric and derive the corresponding thermodynamic quantities, including the angular velocity and surface gravity at the horizon. In Sec.~\ref{sec:consistency}, we obtain the integrability condition for the entropy and investigate several classes of solutions, including those with area-dependent and non-area-dependent entropy. We also discuss the implications of thermodynamic consistency for commonly used parameterizations of the JP metric. In Sec.~\ref{generalsolutions}, we derive the general local solution of the integrability condition and clarify its relation to the restricted solutions obtained in Sec.~\ref{sec:consistency}. In Sec.~\ref{sec:carterviolation}, we extend our analysis to more general stationary and axisymmetric geometries that break the Carter symmetry and investigate the restrictions arising from horizon regularity, the zeroth law, and entropy integrability. Finally, Sec.~\ref{sec:conclusion} is devoted to our conclusions.

\section{The JP metric and its thermodynamics}
\label{sec.spacetime}

In this paper, we first consider the class of axisymmetric and stationary spacetimes proposed by Johannsen and Psaltis (the JP spacetime)~\cite{Johannsen:2011dh, Johannsen:2013szh}. The metric of the JP spacetime has a few deformation functions that quantify its departure from the Kerr metric, and has been widely considered as a general parameterization of non-Kerr black hole spacetimes in the literature (see Sec.~\ref{sec.intro}). In the Boyer–Lindquist coordinates $(t, r, \theta, \phi)$, the components of the JP metric are
\begin{align}
g_{tt} &=-\frac{\tilde{\Sigma}\left[\Delta-a^2A_2(r)^2\sin^2\theta\right]}{\left[\left(r^2+a^2\right)A_1(r)-a^2A_2(r)\sin^2\theta\right]^2}\,,\\
g_{t\phi} &=-\frac{a\left[\left(r^2+a^2\right)A_1(r)A_2(r)-\Delta\right]\tilde{\Sigma}\sin^2\theta}{\left[\left(r^2+a^2\right)A_1(r)-a^2A_2(r)\sin^2\theta\right]^2}\,,\\
g_{rr}&=\frac{\tilde{\Sigma}}{\Delta A_5(r)}\,, \qquad g_{\theta\theta} = \tilde{\Sigma}\,,\\
g_{\phi\phi}&=\frac{\tilde{\Sigma}\sin^2\theta\left[\left(r^2+a^2\right)^2A_1(r)^2-a^2\Delta \sin^2\theta\right]}{\left[\left(r^2+a^2\right)A_1(r)-a^2A_2(r)\sin^2\theta\right]^2}\,,
\end{align}
where
\begin{equation}
\Delta = r^2 - 2 M r + a^2 \,, \qquad \tilde{\Sigma} = r^2 + a^2 \cos^2\theta + f(r)\,,
\end{equation}
and the deformation functions $A_1(r)$, $A_2(r)$, $A_5(r)$, and $f(r)$ are all functions of $r$. Note that we have assumed $G=c=1$. The mass and spin of the black hole are represented by $M$ and $a$, respectively. When the deformation functions are set to $A_1(r) = A_2(r) = A_5(r) = 1$ and $f(r) = 0$, the JP metric reduces to the standard Kerr one. Note that the asymptotic flatness condition also requires $A_1(\infty) = A_2(\infty) = A_5(\infty) = 1$. The event horizon $r_h$ is given by $\Delta(r_h) = 0$, i.e., 
\begin{equation}
\Delta(r_h) = r_h^2 - 2 M r_h + a^2 = 0\,,
\label{horizon}
\end{equation}
which is exactly the same as the Kerr case.

The first law of black-hole thermodynamics essentially relates the change of the energy $E$ of the black hole to its entropy $S$ and the angular momentum $J$, i.e.,
\begin{equation}
dE = T dS + \Omega dJ\,, \label{1stlaw}
\end{equation}
where $\Omega$ and $T$ represent the angular velocity on the horizon and the black-hole temperature, respectively. To investigate the first law in the context of the JP black hole spacetime, one has to compute its angular velocity $\Omega$ and the temperature $T$.

For the JP black hole, the angular velocity on the horizon is
\begin{equation}
\Omega=-\frac{g_{tt}}{g_{t\phi}}\bigg|_{r=r_h}=-\frac{g_{t\phi}}{g_{\phi\phi}}\bigg|_{r=r_h}=\frac{a}{2Mr_h}\frac{A_2(r_h)}{A_1(r_h)}\,,
\label{Omega}
\end{equation}
which is a constant at the horizon $r_h$. Consider the combination $l^\mu=k^\mu+\Omega m^\mu$ of the two Killing vectors $k^\mu=(1,0,0,0)$ and $m^\mu=(0,0,0,1)$, which correspond respectively to the stationarity and axisymmetry of the spacetime. It turns out that the angular velocity \eqref{Omega} satisfies $l^\mu l_\mu=0$ at the event horizon. Therefore,  the event horizon $r_h$ is also a Killing horizon.

With the angular velocity $\Omega$ and after showing that the horizon is a Killing horizon, one can use the combination $l^\mu$ to define the black-hole temperature $T$ through the surface gravity $\kappa$ at the horizon:
\begin{equation}
T\equiv\frac{\kappa}{2\pi}\,,
\end{equation}
where
\begin{equation}
\kappa \equiv \sqrt{-\frac{\left(\nabla_\mu l_\nu\right) \left(\nabla^\mu l^\nu\right)}{2}} = \left(\frac{r_h-M}{r_h^2+a^2}\right) \frac{\sqrt{A_5(r_h)}}{A_1(r_h)}\,, \label{surfacegravityjp}
\end{equation}
with $\nabla_\mu$ representing the covariant derivative. In summary, the thermodynamic quantities of the JP black hole are given by (see also Ref.~\cite{Heumann:2022cyi})
\begin{align}
E=M&\,,\quad J=Ma\,,\nonumber\\
\Omega=\frac{a}{2Mr_h}\frac{A_2(r_h)}{A_1(r_h)}=\frac{a}{r_h^2+a^2}\frac{A_2(r_h)}{A_1(r_h)}&\,,\quad
T=\frac{r_h-M}{2\pi\left(r_h^2+a^2\right)}\frac{\sqrt{A_5(r_h)}}{A_1(r_h)}\,. \label{thermoquantitie}
\end{align}
Note that in the second equality in the expression of $\Omega$, we have used the horizon condition~\eqref{horizon}.

\section{Consistency of thermodynamics}
\label{sec:consistency}

The first law of black-hole thermodynamics, i.e., Eq.~\eqref{1stlaw}, states how the changes in thermodynamic quantities \eqref{thermoquantitie} are related to one another. However, to have a consistent thermodynamic property, e.g., a well-defined entropy $S$, one has to ensure that the entropy is integrable from the first law. The integrability of entropy imposes a few consistency conditions on the underlying spacetime metric. In this section, we will derive the consistency condition of the first law of thermodynamics explicitly in the case of the JP black hole.

In the JP metric, the deformation functions $A_i(r)$ and $f(r)$ are functions of $r$ only, and they do not depend on other coordinates $(t,\theta,\phi)$. However, in terms of thermodynamic variables, these functions can also depend on $M$ and $a$. The point is that, at the horizon $r_h$, the variables $(r_h,M,a)$ are not totally independent.  Recall that the horizon $r_h$ of the JP metric is determined by Eq.~\eqref{horizon}, i.e., $\Delta(r_h)=0$. Taking its total derivative, one can obtain
\begin{equation}
0=d\Delta(r_h)=2r_h\left(\partial_Mr_hdM+\partial_ar_hda\right)+2ada-2r_hdM-2M\left(\partial_Mr_hdM+\partial_ar_hda\right)\,.
\end{equation}
Treating $M$ and $a$ as two independent variables, we get the following relations
\begin{equation}
\partial_Mr_h=\frac{r_h}{r_h-M}\,,
\label{pmrh}\qquad
\partial_ar_h=-\frac{a}{r_h-M}\,.
\end{equation}
Thus, when the deformation functions at the horizon are expressed explicitly in terms of $(r_h,M,a)$, i.e., $A_i=A_i(r_h,M,a)$ and $f=f(r_h,M,a)$, one should consider the following appropriate total derivative operators 
\begin{align}
D_M &\equiv \frac{\partial}{\partial M} + \frac{r_h}{r_h-M} \frac{\partial}{\partial r_h}\,, \label{totdm}\\ 
D_a &\equiv \frac{\partial}{\partial a} - \frac{a}{r_h-M} \frac{\partial}{\partial r_h}\,.
\label{totda}
\end{align}

Now, we rewrite the first law \eqref{1stlaw} as
\begin{equation}
dS=\frac{dM-\Omega dJ}{T}\,.
\end{equation}
From the chain rule, one gets
\begin{align}
D_MS&=\frac{1-\Omega a}{T}=2\pi\frac{N}{D}\,,\label{pms}\\
D_aS&=-\frac{\Omega M}{T}=-2\pi\frac{Ma A_2}{D}\label{pas}\,,
\end{align}
where we have defined
\begin{align}
N &\equiv a^2(A_1-A_2)+r_h^2A_1 
= (r_h^2+a^2)A_1-a^2A_2\,,
\label{ndef} \\
D &\equiv (r_h-M)\sqrt{A_5}\,.
\label{ddef}
\end{align}
Note that we have omitted the notation showing explicit dependence of the deformation functions on $(r_h,M,a)$ for simplicity.

The existence of a well-defined entropy $S$,{\footnote{We assume that the black hole is nonextremal. The extremal case where $M^2=a^2$ and $T=0$ requires a separate treatment.}} i.e., the integrability condition, requires
\begin{equation}
D_a D_M S = D_M D_a S\,.
\label{gcond}
\end{equation}
Substituting $D_M S$ and $D_a S$ in~\eqref{pms} and \eqref{pas} into this, and using the total derivative operators, we have  
\begin{equation}
D_a \left(\frac{N}{D}\right) + D_M \left(\frac{MaA_2}{D}\right) = 0\,,
\end{equation}
which can be expanded as
\begin{equation}
D_a N + D_M (M a A_2) - N D_a \ln D - M a A_2 D_M \ln D = 0\,. \label{expandint}
\end{equation}
Since $D=(r_h-M)\sqrt{A_5}$, meaning that
\begin{equation}
\ln D = \ln(r_h-M)+\frac12\ln A_5\,,
\end{equation}
we have
\begin{align}
D_M\ln D &= \frac{M}{(r_h-M)^2} + \frac12D_M\ln A_5\,, \\
D_a\ln D &= -\frac{a}{(r_h-M)^2} + \frac12D_a\ln A_5\,.
\end{align}
Substituting them into Eq.~\eqref{expandint}, one can derive the explicit form of the integrability constraint
\begin{align}
D_aN + D_M(MaA_2) + \frac{aN}{(r_h-M)^2} - \frac{M^2aA_2}{(r_h-M)^2} - \frac{N}{2}D_a\ln A_5 - \frac{MaA_2}{2}D_M\ln A_5 =0\,,
\label{generalcondition}
\end{align}
where $N$ is given in Eq.~\eqref{ndef}, and the total derivatives $D_M$ and $D_a$ are given by Eqs.~\eqref{totdm} and \eqref{totda}, respectively. Eq.~\eqref{generalcondition} is the general expression of the consistency condition we are going to consider in the JP case.

According to Eq.~\eqref{generalcondition}, the integrability of entropy $S$ imposes one differential relation among $A_1$, $A_2$, and $A_5$. It does not, by itself, uniquely determine the three functions. In particular, if $A_1$ and $A_2$ are specified, the above equation becomes a first-order partial differential equation for $A_5$. Conversely, if $A_5$ is known, it constrains $A_1$ and $A_2$. We also find that the consistency condition does not impose any constraint on the function $f$ appearing in $\tilde\Sigma$, since it does not affect the thermodynamic relation.

With the general expression of the consistency condition~\eqref{generalcondition}, in the following subsections, we will give explicit solutions in some specific scenarios, starting from the simple cases to more general ones.

\subsection{Solutions whose entropy is a function of area}
\label{entropyarea}

Motivated by the well-known area law of the Kerr black hole, we first investigate the putative connection between the entropy of the JP black hole and the horizon area. The deformations of the JP metric modify the horizon geometry and, consequently, its area. Assuming that $A_1(r_h)$ and the denominator below are positive, the horizon area of the JP black hole is
\begin{align}
A_\mathrm{JP} ={}& 2 \pi  (r_h^2 + a^2)  A_1(r_h) \int_0^\pi \frac{r_h^2 + a^2 \cos^2\theta + f(r_h)}{(r_h^2 + a^2) A_1(r_h) - a^2 A_2(r_h) \sin^2\theta} \sin\theta\, d\theta
\nonumber\\
={}& 4 \pi (r_h^2 + a^2) \frac{A_1}{A_2} \left( 1 \!+\! \frac{(r_h^2 + a^2) (A_2 - A_1) + f A_2}{a \sqrt{A_2 \left[ (r_h^2 \!+\! a^2) A_1 \!-\! a^2 A_2 \right]}} \arctan\sqrt{\frac{a^2 A_2}{(r_h^2 \!+\! a^2) A_1 \!-\! a^2 A_2}} \right)\,.
\label{CMJPAREA}
\end{align}
For brevity, the functions $A_1, A_2$, and $f$ in the above expression are understood to be evaluated at the horizon, $r = r_h$. One can see from Eq.~\eqref{CMJPAREA} that the JP horizon area explicitly depends on the deformation function $f$. However, the function $f$ does not appear in the consistency condition \eqref{generalcondition}. So solutions with a well-defined entropy that satisfy the consistency condition~\eqref{generalcondition} generically would involve $f$.

To proceed, we recall that the entropy of the Kerr black hole satisfies the area law, i.e., 
\begin{equation}
S_{\textrm{Kerr}} = \frac{A_h}{4}\,,
\end{equation}
where 
\begin{equation}
A_h = 4 \pi (r_h^2 + a^2)\,,
\label{horizonarea}
\end{equation}
is the horizon area for the Kerr solution. From Eq.~\eqref{CMJPAREA}, one sees that the horizon area of JP black holes reduces to this Kerr expression when $A_1 = A_2$ and $f = 0$ at the horizon. In some examples of non-Kerr black holes, although the explicit area law could be broken, the entropy still remains a function of the horizon area $A_h$ \cite{Chen:2022xjk, Chen:2023wdg}. So it is of interest to consider whether the consistency condition admits solutions whose entropy is a function of $A_h$.

In this case, i.e., $S=S(A_h)$, using the chain rule and Eq.~\eqref{horizonarea}, one can rewrite $D_M S$ as
\begin{equation}
D_M S(A_h) = \frac{D_M A_h}{4} X(A_h) = 2 \pi r_h \left( \partial_M r_h \right) X(A_h) \,,
\label{pmsa}
\end{equation}
where $X(A_h) \equiv 4 \, \partial_{A_h} S(A_h)$. Equating  Eq.~\eqref{pmsa} with \eqref{pms} and using the first relation in Eq.~\eqref{pmrh}, we find
\begin{equation}
X(A_h) = \frac{A_1(r_h, M, a)}{\sqrt{A_5(r_h, M, a)}} 
+ \frac{a^2}{r_h^2 \sqrt{A_5(r_h, M, a)}} \left[ A_1(r_h, M, a) - A_2(r_h, M, a) \right] \,.
\label{sol1}
\end{equation}
We would like to emphasize again that $(r_h,M,a)$ are not completely independent. They are related by the horizon condition \eqref{horizon}.

Since $X(A_h)$ is a function of the area $A_h$ by definition, $D_a S$ can be expressed as
\begin{equation}
D_a S(A_h) = \frac{D_a A_h}{4} X(A_h) = 2 \pi \left( a + r_h \partial_a r_h \right) X(A_h)\,.\label{paS2}
\end{equation}
Equating Eqs.~\eqref{pas} and \eqref{paS2}, and using the second equation of Eq.~\eqref{pmrh}, one obtains
\begin{equation}
X(A_h) = \frac{A_1(r_h, M, a)}{\sqrt{A_5(r_h, M, a)}}\,, \label{eq_XAh}
\end{equation} 
which should be a function of the area $A_h$. Together with Eq.~\eqref{sol1}, this leads to a constraint equation
\begin{equation}
A_1(r_h, M, a) - A_2(r_h, M, a) = 0 \,.
\label{a1ea2}
\end{equation}
If this condition is satisfied, the entropy can be integrated as
\begin{equation}
S = \int \frac{X(A_h)}{4} dA_h\,.
\label{entropyX}
\end{equation}
In this analysis, we have started with the entropy which is a function of $A_h$, thus obviously satisfies the consistency~\eqref{gcond}, and have found that it gives a restriction on the metric $A_1=A_2$.

Conversely, if we start with the constraint on the metric $A_1 = A_2$, then the general consistency condition~\eqref{generalcondition} leads to
\begin{equation}
a\, r_h\, \partial_{r_h} \ln\frac{A_1}{\sqrt{A_5}} - M a\, \partial_M \ln\frac{A_1}{\sqrt{A_5}} - r_h^2\, \partial_a \ln\frac{A_1}{\sqrt{A_5}} = 0\,.
\label{conditiona1a2}
\end{equation}
The general consistent solution is precisely that $X$, which is given by $X=A_1/\sqrt{A_5}$, depends only on the two combinations $r_h^2 + a^2$ and $M r_h$:
\begin{equation}
X(A_h) = X(M r_h, r_h^2 + a^2)\,.
\end{equation}
We would like to point out here that the consistency does not put any constraint on $f$. If we further set $f=0$, the area of JP black hole~\eqref{CMJPAREA} coincides with that of the Kerr black hole. So the above solution is among the allowed entropy by the consistency.
Note that $2Mr_h=r_h^2+a^2$ on the horizon, so the general solution $X$ is a function of $A_h$ alone. This is consistent with the presupposition made in Eq.~\eqref{pmsa}, i.e., $X$ is a function of $A_h$, from which we derived the condition \eqref{a1ea2}. It should be mentioned that if $A_1^2=A_5$ such that $X=1$, one gets the usual area law $S=A_h/4$.

In what follows in this section, we take some ansatz on the metric and examine what the consistency condition~\eqref{generalcondition} tells us.

\subsection{Solutions whose entropy is not a function of horizon area}
\label{subsec:bb}

It is interesting to see whether we can find more general solutions by specifying $A_1$ and $A_2$, and imposing the consistency condition, which is a consequence of the first law of black-hole thermodynamics. According to the analysis in the previous subsection, we expect that the admissible entropy may not be expressible solely as a function of horizon area, unless $A_1 = A_2$ and the additional condition $f = 0$ is satisfied, ensuring that $A_\mathrm{JP} = A_h$. We will show that this is indeed the case.

\subsubsection{Solutions for $A_2 = c_1, A_5 = c_2$}

For the simple case in which we consider $A_2=c_1$ and $A_5=c_2$ with constant $c_1$ and $c_2$, and a nontrivial $A_1 = A_1(r_h, M, a)$, the consistency condition~\eqref{generalcondition} imposes the following constraint:
\begin{equation}
2 a r_h (r_h^2 - a^2) \partial_{r_h} A_1 - (r_h^2 - a^2)^2 \partial_a A_1 - 2 a (r_h^2 + a^2) (A_1 - c_1) = 0\,.
\label{const1}
\end{equation}
The associated solution is 
\begin{equation}
\label{eq_solA1}
A_1 = c_1 + \frac{r_h^2 - a^2}{r_h^2} \tilde A_1\left( M, \frac{r_h^2 + a^2}{r_h} \right)\,,
\end{equation}
where $\tilde A_1$ is another arbitrary function of $M$ and $(r_h^2 + a^2)/r_h$.
At this point, we would like to emphasize that the function $\tilde{A}_1$ cannot be \textit{too arbitrary}. Instead, in addition to its functional form required by Eq.~\eqref{eq_solA1} at the horizon, when extended beyond the horizon, it has to be constrained such that the asymptotic flatness condition is satisfied, i.e., $A_1\rightarrow 1$ when $r\rightarrow\infty$. Similar constraints required by the asymptotic flatness condition have to be taken into account also for other deformation functions in different cases that we will discuss afterwards. 

\subsubsection{Solution for $A_1 =c_1, A_5 = c_2$}

On the other hand, if we consider  $A_1 = c_1$ and $A_5 = c_2$ with $A_2$ arbitrary, the constraint from consistency~\eqref{generalcondition} gives
\begin{align}
& r_h (r_h^2 - a^2) (r_h^2 + 3 a^2) \partial_{r_h} A_2 + M (r_h^2 - a^2)^2 \partial_M A_2 
\nonumber\\
&- a (r_h^2 - a^2)^2 \partial_a A_2 - 2 (r_h^2 + a^2)^2 (A_2 - c_1) = 0\,,
\label{const2}
\end{align}
and the solution is
\begin{equation}
\label{eq_solA2}
A_2 = c_1 + \frac{r_h^2 - a^2}{a r_h} \tilde A_2\left( \frac{a (r_h^2 + a^2)}{r_h}, M a \right)\,,
\end{equation}
where $\tilde A_2$ is an arbitrary function of $a (r_h^2 + a^2)/r_h$ and $M a$.

Obviously, in the above two cases, neither $A_1$ in~\eqref{eq_solA1} nor $A_2$ in~\eqref{eq_solA2} is a function of the Kerr horizon area. Consequently, the entropy is not a function of the Kerr horizon area in either case.

\subsubsection{Solution for $A_5 = c_2$}

For a more general case with only assuming $A_5 = c_2$, the consistency constraint~\eqref{generalcondition} leads to 
\begin{align}
\label{const3}
(r_h^2 &-  a^2) \Bigl[ 2 a r_h (r_h^2 + a^2) \partial_{r_h} A_1 - (r_h^2 + a^2) (r_h^2 - a^2) \partial_a A_1 - a r_h (r_h^2 + 3 a^2) \partial_{r_h} A_2 \nonumber\\
& \qquad - M a (r_h^2 - a^2) \partial_M A_2 + a^2 (r_h^2 - a^2) \partial_a A_2 \Bigr] - 2 a (r_h^2 + a^2)^2 \left( A_1 - A_2 \right) = 0\,. 
\end{align}
In this case, there is only one equation for two functions, so it appears that the solutions cannot be uniquely determined.
However, we notice that this constraint is a linear combination of the constraints~\eqref{const1} and \eqref{const2}, so the solutions~\eqref{eq_solA1} and \eqref{eq_solA2} are both simultaneous solutions of the constraint~\eqref{const3}. It is true that this may not be a general solution of the constraint~\eqref{const3}, but it is a more general one than the previous cases.

We would like to mention that, for the special case in which $A_1 = A_2$, the consistent condition \eqref{const3} reduces to Eq.~\eqref{conditiona1a2} with a constant $A_5$. In this case, the solution reduces to the special case \eqref{eq_XAh} with a constant $A_5$, implying that $A_1$ is a function of the area $A_h$.

\subsubsection{Solution for $A_2 = 1$ and $A_1=B_1+1$}

In this case, the consistency  constraint~\eqref{generalcondition} gives
\begin{align}
\label{conditiona2b1}
&(r_h^2 - a^2)^2 \left( a r_h \partial_{r_h} A_5 - M a \partial_M A_5 - r_h^2 \partial_a A_5 \right)
\nonumber\\
-\,& (r_h^2 + a^2) (r_h^2 - a^2) B_1 A_5 \left[ 2 a r_h \partial_{r_h} \ln\frac{B_1^2}{A_5}
- (r_h^2 - a^2) \partial_a \ln\frac{B_1^2}{A_5} - 4 a \frac{r_h^2 + a^2}{r_h^2 - a^2} \right] = 0\,.
\end{align}
If we choose $A_5 = A_5(r_h^2 + a^2, M r_h)$ such that the first line on the left-hand side of Eq.~\eqref{conditiona2b1} vanishes, then one can obtain
\begin{equation}
A_1 = 1 + \frac{r_h^2 - a^2}{r_h^2} \tilde A_1\left( \frac{r_h^2+a^2}{r_h}, M \right) \sqrt{A_5}\,.\label{moregenerala1}
\end{equation}

\subsubsection{A more general class of solutions}
\label{gs}

Inspired by the solutions discussed in the previous cases, i.e., Eqs.~\eqref{eq_solA1}, \eqref{eq_solA2}, and \eqref{moregenerala1}, we find the following more general ansatz for $A_1$ and $A_2$:
\begin{align}
\label{lgsol1}
A_1 &= c_1 + \frac{r_h^2 - a^2}{r_h^2} \tilde A_1\left( \frac{r_h^2+a^2}{r_h}, M \right) \sqrt{A_5}\,,
\\
\label{lgsol2}
A_2 &= c_1 + \frac{r_h^2 - a^2}{a r_h} \tilde A_2\left( \frac{a (r_h^2 + a^2)}{r_h}, M a \right) \sqrt{A_5}\,.
\end{align}
Inserting this solution into the constraint~\eqref{generalcondition}, one gets
\begin{align}
ar_h \partial_{r_h} A_5- Ma \partial_M A_5 -r_h^2 \partial_a A_5=0\,.
\end{align}
The solution of this constraint is
\begin{equation}
A_5 = A_5(r_h^2 + a^2, M r_h)\,.
\label{generala5}
\end{equation}
This solution, i.e., Eqs.~\eqref{lgsol1}, \eqref{lgsol2}, and \eqref{generala5}, contains all the special solutions we have discussed until now, except for Subsec.~\ref{entropyarea}.

When evaluated at the horizon, the functions $\tilde A_1$, $\tilde A_2$, and $A_5$ in the general solution take the forms
\begin{equation}
\tilde A_1 = \tilde A_1(M), \quad \tilde A_2 = \tilde A_2(J), \quad A_5 = A_5(A_h)\,.
\label{generalguess}
\end{equation}
Substituting Eq.~\eqref{generalguess} into Eqs.~\eqref{pms} and \eqref{pas}, the derivatives of the entropy with respect to $M$ and $a$ are then given by
\begin{eqnarray}
D_M S &=& \frac{c_1}{4 \sqrt{A_5(A_h)}} \frac{dA_h}{dM} - 4 \pi \tilde A_2(J) \frac{dJ}{dM}+ 8 \pi M \tilde A_1(M)\,,
\\
D_a S &=& \frac{c_1}{4 \sqrt{A_5(A_h)}} \frac{dA_h}{da} - 4 \pi \tilde A_2(J) \frac{dJ}{da}\,.
\nonumber
\end{eqnarray}
Therefore, the entropy can be expressed as
\begin{equation}
S = \int \frac{c_1d A_h}{4 \sqrt{A_5(A_h)}} - 4 \pi \int \tilde A_2(J) \, dJ
+ 8 \pi \int M \tilde A_1(M) \, dM\,.\label{entropy3.40}
\end{equation}
The first term is a function of $A_h$, whereas the other two terms are not. In this case, the entropy can be a function of $A_h$ only when $\tilde A_1=\tilde A_2=0$ at the horizon.

\subsection{Implications on the metric parameterization}
\label{subsec:implication}

After showing some examples of solutions that solve the general consistency condition \eqref{generalcondition} given $A_1$ and/or $A_2$, in this subsection, we will discuss the possible implications of the consistency condition in the context of choosing proper parameterizations for $A_1(r)$, $A_2(r)$, and $A_5(r)$. This discussion is crucial in justifying the validity of the existing parameterization in the literature from the perspective of thermodynamic consistency.

In the literature, the deformation functions $A_1(r)$, $A_2(r)$, and $A_5(r)$ are commonly parameterized as (see \cite{Kumar:2024utz} and references therein){\footnote{We have included the gravitational constant $G$ here in order to clarify the dimensions of the expanding coefficients. In the units $\hbar=c=1$, we have $[G]=[L]^2=[M]^{-2}$. }} 
\begin{align}
A_1(r)&=1+\sum_{n=3}^\infty a_{1n}\left(\frac{GM}{r}\right)^n\,,\nonumber\\
A_2(r)&=1+\sum_{n=2}^\infty a_{2n}\left(\frac{GM}{r}\right)^n\,,\nonumber\\
A_5(r)&=1+\sum_{n=2}^\infty a_{5n}\left(\frac{GM}{r}\right)^n\,,
\label{parajp}
\end{align}
where $a_{jn}$ are dimensionless deformation parameters. If we assume that the parameterization~\eqref{parajp} is valid all the way down to the event horizon, we can check whether the parameterization satisfies thermodynamic consistency.

According to the discussions in the previous subsections, the consistency can be satisfied with the entropy being a function of $A_h$. The consistency condition requires that $A_1=A_2$ and $X\equiv A_1/\sqrt{A_5}$ be a function of $A_h$ at the horizon. Applying the parameterization~\eqref{parajp} to $X$ and recasting the parameterization in terms of an expansion with respect to $1/(Mr)^n$, one can see that the coefficients for each term are proportional to $(GM^2)^n$. Therefore, the standard parameterization \eqref{parajp} does not generically satisfy the thermodynamic consistency conditions for an entropy depending only on the area $A_h$. Such consistency may be recovered only if additional relations among the deformation coefficients are imposed.

In the case where entropy is not a function of $A_h$, one can use the general results~\eqref{lgsol1}, \eqref{lgsol2}, and~\eqref{generala5} to check how the consistency condition places constraints on the deformation functions. First, it should be emphasized that, at the horizon, the arguments in the functions $\tilde{A}_1$, $\tilde{A}_2$, and $A_5$ can be arbitrarily replaced by using the horizon condition $r_h^2-2GMr_h+a^2=0$, e.g., $r_h^2+a^2\leftrightarrow Mr_h$. After choosing a set of arguments for $\tilde{A}_1$, $\tilde{A}_2$, and $A_5$, we extend these deformation functions beyond the horizon by assuming that their functional dependence on the arguments holds outside the horizon, so do the prefactors in front of $\tilde{A}_1$ and $\tilde{A}_2$. Through such manipulation, one can see that the explicit dependence of the prefactors on the spin parameter $a$ immediately suggests that the deformation functions $A_1$ and $A_2$ should, in general, also have explicit $a$-dependence.

Furthermore, the asymptotic flatness condition, i.e., $A_1$, $A_2$, and $A_5$ should reduce to unity at large $r$, can restrict the choice of the arguments of the deformation functions. As an explicit example, we replace the first argument of $\tilde{A}_2$ in Eq.~\eqref{lgsol2} by $Ma$, such that $\tilde{A}_2=\tilde{A}_2(Ma)$ at the horizon, then extend it toward large $r$. Since $\tilde{A}_2$ is a constant and $A_5\rightarrow 1$ at large $r$, the asymptotic flatness condition $A_2|_{r\rightarrow\infty}\rightarrow1$ implies that $\tilde{A}_2=0$ and $c_1=1$, which further implies that $\tilde{A}_1$ either has $r$-dependence that decays to zero at large $r$, or vanishes identically if $\tilde{A}_1=\tilde{A}_1(M)$.

\section{General solution of the thermodynamic consistency condition}
\label{generalsolutions}

We now derive the general local solution of the thermodynamic
consistency condition~\eqref{generalcondition}. The important point is that, on the horizon, $r_h$ is not an independent thermodynamic variable. It satisfies~\eqref{pmrh}.
Consequently, the thermodynamic quantities are functions on the two-dimensional state space parametrized by $(M,a)$. The integrability condition~\eqref{generalcondition} is precisely the equality of the
mixed derivatives of these two equations.

\subsection{Characteristic formulation}
\label{char}

It is useful to introduce the two functions (c.f., Eqs.~\eqref{pms} and \eqref{pas})
\begin{equation}
P(M,a) \equiv \frac{N}{(r_h-M)\sqrt{A_5}}\,, \qquad
Q(M,a) \equiv \frac{MaA_2}{(r_h-M)\sqrt{A_5}}\,.
\label{eq41}
\end{equation}
Here and below all functions are understood to be evaluated on the outer horizon~$r_h$.

Eq.~\eqref{generalcondition} can then be written simply as
\begin{equation}
\frac{\partial P}{\partial a} + \frac{\partial Q}{\partial M}
=0\,.
\label{eqPQ}
\end{equation}
Thus $(P,Q)$ is a divergence-free vector field on the
two-dimensional $(a,M)$ state space.

The characteristic curves of Eq.~\eqref{eqPQ} can be
introduced by regarding $P$ and $Q$ as the components of a
divergence-free flow. Locally, a divergence-free vector field in two dimensions admits a stream function. Hence there exists a function $S(M,a)$ such that
\begin{equation}
P=\frac{1}{2\pi}\frac{\partial S}{\partial M}\,,
\qquad
Q=-\frac{1}{2\pi}\frac{\partial S}{\partial a}\,.
\label{eq43}
\end{equation}
The consistency condition is therefore solved identically.

Equivalently, this follows from the method of characteristics applied to the first-order equation~\eqref{eqPQ}.
The characteristic integration introduces one arbitrary potential
function, which is precisely the entropy $S$. A second arbitrary function remains because $A_5$ does not have to be fixed by the integrability condition.

\subsection{General solution}

According to the result in Subsec.~\ref{char}, we can have two independent functions in general solutions. Let
\begin{equation}
A_5(M,a)
\label{eqf}
\end{equation}
be an arbitrary positive function.
The second arbitrary function is the entropy
\begin{equation}
S=S(M,a)\,.
\label{eqs}
\end{equation}
Solving Eqs.~\eqref{pms} and \eqref{pas}, or equivalently, Eq.~\eqref{eq41} with the identification \eqref{eq43}, we find
\begin{align}
\label{gsol1}
A_1 &=\frac{(r_h-M)\sqrt{A_5}}{2\pi(r_h^2+a^2)}\left(\partial_M S-\frac{a}{M}\partial_a S \right)\,, \\
\label{gsol2}
A_2 &= -\frac{(r_h-M)\sqrt{A_5}}{2\pi M a}\partial_a S\,.
\end{align}
Note again that both functions $S(M,a)$ and $A_5(M,a)$ are \textit{arbitrary functions, subject only to the required regularity and positivity conditions}.

Eqs.~\eqref{gsol1} and \eqref{gsol2} constitute
the general local solution of the thermodynamic integrability condition on the nonextremal horizon state space. In search of solutions satisfying the thermodynamic integrability, these equations are useful in that, given a pair of arbitrary functions $S(M,a)$ and $A_5(M,a)$, one can directly solve for the corresponding solutions for $A_1$ and $A_2$.

\subsection{Relation to the solutions of Subsec.~\ref{entropyarea}}

To see how the general local solution \eqref{gsol1} and \eqref{gsol2} can reproduce the previous specific results, we first consider the scenario discussed in Subsec.~\ref{entropyarea}. In this case, we take the entropy given by Eq.~\eqref{entropyX}, i.e.,
\begin{equation}
S = \int \frac{X(A_h)}{4} dA_h\,,
\end{equation}
with $X=A_1/\sqrt{A_5}$. We then insert this entropy into Eqs.~\eqref{gsol1} and \eqref{gsol2}. Using the chain rule \eqref{pmsa} and \eqref{paS2}, then replacing $\partial_M r_h$ and $\partial_a r_h$ by utilizing Eq.~\eqref{pmrh}, the general solution \eqref{gsol1} and \eqref{gsol2} leads to an identity equation $A_1=A_1$, and a constraint $A_2=A_1$, respectively. The constraint $A_2=A_1$ is precisely what we obtained in Eq.~\eqref{a1ea2}.

\subsection{Relation to the solutions of Subsec.~\ref{gs}}

The solutions given by Eqs.~\eqref{gsol1} and \eqref{gsol2} are more general than the particular solution presented in Subsec.~\ref{gs}. In that subsection, the functions
$A_1$ and $A_2$ were restricted to the special forms
\begin{align}
A_1 &= c_1+ \frac{r_h^2-a^2}{r_h^2} \tilde A_1 \sqrt{A_5}\,,
\\
A_2 &=c_1+ \frac{r_h^2-a^2}{ar_h} \tilde A_2 \sqrt{A_5}\,,
\end{align}
which led to
\begin{equation}
A_5=A_5(r_h^2+a^2,Mr_h)\,.
\end{equation}
These restrictions select a particular subclass of the general solutions of Eqs.~\eqref{gsol1} and \eqref{gsol2}.

To see this explicitly, we choose the following form of the entropy (c.f. Eq.~\eqref{entropy3.40})
\begin{equation}
S = \int^{A_h}
\frac{c_1 dA}{4\sqrt{A_5(A)}}
-4\pi\int^J \tilde A_2(J') dJ'
+8\pi\int^M M'\tilde A_1(M')dM'\,.
\end{equation}
The general formulas Eqs.~\eqref{gsol1} and \eqref{gsol2} then reduce to the specific solution displayed in Eqs.~\eqref{lgsol1} and \eqref{lgsol2}.

Consequently, the solution in Subsec.~\ref{gs} should be regarded as a
particularly useful restricted one rather than as the most
general local solution of Eq.~\eqref{generalcondition}.

\subsection{A useful parametrization around Kerr}

Generally suppose that we parametrize
\begin{align}
S=S_{\rm Kerr}+\Delta S\,,
\end{align}
where
\begin{equation}
S_{\rm Kerr}=\pi(r_h^2+a^2)\,.
\end{equation}
If we choose an arbitrary $A_5$,
the general solution given by Eqs.~\eqref{gsol1} and \eqref{gsol2} becomes
\begin{align}
A_1 &= \sqrt{A_5} \left[ 1+ \frac{r_h-M}{2\pi(r_h^2+a^2)}
\left( \frac{\partial\Delta S}{\partial M}
-\frac{a}{M}\frac{\partial\Delta S}{\partial a} \right)
\right]\,, \\
A_2 &= \sqrt{A_5}\left[ 1-\frac{r_h-M}{2\pi Ma}
\frac{\partial\Delta S}{\partial a} \right]\,.
\end{align}
Thus, an arbitrary deformation of the entropy, together with an arbitrary choice of $A_5$, generates a thermodynamically consistent deformation of $A_1$ and $A_2$.

For example, taking
\begin{equation}
A_5=1\,,
\qquad
\Delta S= \gamma\frac{a^2}{M^2}\,,
\end{equation}
gives\footnote{In the non-spinning limit, i.e., $a=0$, the entropy in this case reduces to $S_\textrm{Kerr}$. One may naively expect that $A_1$ and $A_2$ should reduce to one, and the second line of Eq.~\eqref{examplea1a2} seems inconsistent. However, the JP metric by construction already allows an undetermined $A_2$ in the non-spinning limit, subject to the condition that $A_2$ does not diverge in this limit. Therefore, there is no contradiction.}
\begin{align}
A_1 &= 1+\gamma \frac{2a^2(M-r_h)}{\pi (r_h^2+a^2) M^3}\,, \nonumber\\
A_2 &= 1+\gamma\frac{(M-r_h)}{\pi M^3}\,.\label{examplea1a2}
\end{align}
This is a non-area-law solution of the thermodynamic consistency
condition and is neither contained in the restricted $A_1=A_2$ class nor in the case discussed in Subsec.~\ref{gs}.

\section{Breaking Carter symmetry}
\label{sec:carterviolation}

In this section, we will investigate the relation between the integrability of entropy and the spacetime symmetry of the black hole. The main motivation is to see whether the integrability of entropy would impose certain spacetime symmetry of the black hole under consideration or not. In this paper, we will specifically focus on the Carter symmetry, which is satisfied by the Kerr and the JP metrics, while it can be easily broken in various non-Kerr spacetimes \cite{Konoplya:2016jvv}.

For a stationary and axisymmetric spacetime, the Carter symmetry represents an extra hidden symmetry that corresponds to the existence of a nontrivial rank-two Killing tensor, such that the geodesic dynamics of the spacetime has a sufficient number of conserved quantities and is integrable in the Liouville sense~\cite{Carter:1968rr}. The conserved quantity characterized by the Killing tensor is the Carter constant, which plays the role of a separation constant in the geodesic dynamics such that the geodesic equations can be recast into separable first-order forms. 

The most general metric expression (in the contravariant form) of a stationary and axisymmetric spacetime that preserves the Carter symmetry, in the Boyer-Lindquist coordinates $(t, r, y\equiv\cos\theta, \phi)$, can be written as~\cite{Benenti:1979erw, Papadopoulos:2018nvd}
\begin{align}
g^{tt}&=\frac{\mathcal{A}_5(r)+\mathcal{B}_5(y)}{\mathcal{A}_1(r)+\mathcal{B}_1(y)}\,,\quad g^{t\phi}=\frac{\mathcal{A}_4(r)+\mathcal{B}_4(y)}{\mathcal{A}_1(r)+\mathcal{B}_1(y)}\,,\nonumber\\
g^{\phi\phi}&=\frac{\mathcal{A}_3(r)+\mathcal{B}_3(y)}{\mathcal{A}_1(r)+\mathcal{B}_1(y)}\,,\quad g^{yy}=\frac{\mathcal{B}_2(y)}{\mathcal{A}_1(r)+\mathcal{B}_1(y)}\,,\nonumber\nonumber\\
g^{rr}&=\frac{\mathcal{A}_2(r)}{\mathcal{A}_1(r)+\mathcal{B}_1(y)}\,,\label{PKmetric}
\end{align}
where $\mathcal{A}_i(r)$ and $\mathcal{B}_i(y)$ are arbitrary functions of $r$ and $y$, respectively. The JP metric belongs to this general expression with
\begin{align}
\mathcal{A}_1&=r^2+f(r)\,,\quad \mathcal{B}_1(y)=a^2y^2\,,\nonumber\\
\mathcal{A}_2&=A_5(r)\Delta\,,\quad \mathcal{B}_2(y)=1-y^2\,,\nonumber\\
\mathcal{A}_3&=-\frac{a^2A_2(r)^2}{\Delta}\,,\quad \mathcal{B}_3(y)=\frac{1}{1-y^2}\,,\nonumber\\
\mathcal{A}_4&=-\frac{a\left(r^2+a^2\right)A_1(r)A_2(r)}{\Delta}\,,\quad \mathcal{B}_4(y)=a\,,\nonumber\\
\mathcal{A}_5&=-\frac{\left(r^2+a^2\right)^2A_1(r)^2}{\Delta}\,,\quad \mathcal{B}_5(y)=a^2\left(1-y^2\right)\,.
\end{align}

The general expression~\eqref{PKmetric} allows us to break the Carter symmetry in a systematic and controllable way. In particular, starting from the contravariant form of the metric~\eqref{PKmetric}, one can introduce extra $r$-dependent or $y$-dependent factors to destroy the additive structure among $\mathcal{A}_i(r)$ and $\mathcal{B}_i(y)$ in each metric component such that the Carter symmetry is broken. 

To introduce extra $r$-dependent factors that break the Carter symmetry of the Kerr spacetime, the simplest but quite general way is to leave $\mathcal{A}_i(r)$ as they are in the Kerr case, while promoting all functions $\mathcal{B}_i(y)$ to functions of both $r$ and $y$, that is
\begin{align}
\mathcal{A}_1(r)=r^2\,,\qquad \mathcal{A}_2(r)=\Delta\,,\qquad \mathcal{A}_3(r)=-\frac{a^2}{\Delta}\,,\nonumber\\
\mathcal{A}_4(r)=-\frac{a\left(r^2+a^2\right)}{\Delta}\,,\quad\mathcal{A}_5(r)=-\frac{\left(r^2+a^2\right)^2}{\Delta}\,,\label{kerr53}
\end{align}
and{\footnote{This class of metrics also includes the parameterization of non-Kerr black holes that break equatorial reflection symmetry, which was proposed in Refs.~\cite{Chen:2020aix,Chen:2022lct}.}}
\begin{equation}
\mathcal{B}_i(y)\rightarrow\mathcal{B}_i(r,y)\,.\label{kerr54}
\end{equation}
The $r$-dependence in the functions $\mathcal{B}_i(r,y)$ explicitly breaks the Liouville integrability of the geodesic dynamics; hence the Carter symmetry is lost. 

To proceed with the thermodynamic properties, we assume that the mass and the spin of the black hole can still be given by $M$ and $a$, respectively. This can essentially be achieved by having proper asymptotic behaviors of $\mathcal{B}_i(r,y)$ when $r\rightarrow\infty$. One can show that the event horizon $r_h$ is still given by $\Delta(r_h)=0$. Interestingly, the angular velocity and the surface gravity at the horizon are
\begin{equation}
\Omega=\frac{a}{2Mr_h}\,,\quad\kappa=\frac{r_h-M}{r_h^2+a^2}\,,
\end{equation}
which are exactly the same as those of the Kerr case. In this case, the integrability condition of black-hole entropy is satisfied as in the Kerr case, and it does not impose any constraint on the deviation function $\mathcal{B}_i(r,y)$. If the original metric before introducing $r$-dependence in $\mathcal{B}_i(r,y)$ contains $\mathcal{A}_i(r)$ different from the Kerr ones, the integrability condition of entropy is basically controlled by $\mathcal{A}_i(r)$, and promoting $\mathcal{B}_i(y)$ to $\mathcal{B}_i(r,y)$ does not affect such integrability condition. Therefore, it seems that the general expression~\eqref{PKmetric} for Liouville integrability provides a meaningful separation for the $r$-dependent and $y$-dependent factors in a stationary and axisymmetric metric in terms of how extra $r$-dependent factors being introduced would impact the thermodynamic consistency.

Of course, one can also break the Carter symmetry by promoting $\mathcal{A}_i(r)$ to functions of both $r$ and $y$, i.e., $\mathcal{A}_i(r)\rightarrow\mathcal{A}_i(r,y)$. To explore this possibility, we consider the following $\mathcal{A}_i(r,y)$ functions
\begin{align}
\mathcal{A}_1(r,y) &= r^2 \delta_1(r,y)\,, \qquad \mathcal{A}_2(r,y) = \Delta \delta_2(r,y)\,,
\nonumber\\
\mathcal{A}_3(r,y) &= -\frac{a^2}{\Delta} \delta_3(r,y)\,, \quad \mathcal{A}_4(r,y) = -\frac{a (r^2+ a^2)}{\Delta} \delta_4(r,y)\,,
\nonumber\\
\mathcal{A}_5(r,y) &= -\frac{(r^2 + a^2)^2}{\Delta} \delta_5(r,y)\,,\label{adelta123}
\end{align}
where $\delta_i(r,y)$ remain arbitrary. In this case, the Carter symmetry is broken by the explicit $y$-dependence in $\delta_i(r,y)$. Clearly, the horizon $r_h$ is defined by $\Delta(r_h)=0$. However, computing the Ricci scalar $R$ in this case, one gets
\begin{eqnarray}
R &=& \frac{\mathcal{R}_2 \Delta - \mathcal{R}_3}{\mathcal{R}_1 \Delta}\,,
\\
\mathcal{R}_3 &\equiv& a^4 (r^2 + a^2)^4 \mathcal{B}_2^2 \delta_2^3 (\partial_r \Delta)^2 (\delta_4^2 - \delta_3 \delta_5)^2 (r^2 \delta_1 +\mathcal{B}_1)^2\,,
\nonumber
\end{eqnarray}
where $\mathcal{R}_1$ and $\mathcal{R}_2$ are polynomials in $\Delta$. The Ricci scalar $R$ diverges at the horizon as $1/\Delta$ unless $\mathcal{R}_3$ vanishes there. To ensure that the scalar curvature remains finite on the horizon, we must impose $\mathcal{R}_3 = 0$, which can be satisfied when $H\equiv\delta_4^2 - \delta_3 \delta_5=0$. Imposing $H=0$, it turns out that the Ricci scalar $R = \mathcal{R}_2/\mathcal{R}_1|_{H=0}$ still diverges at the horizon as $1/\Delta$. Following a similar analysis for the remaining expression $R = \mathcal{R}_2/\mathcal{R}_1|_{H=0}$, we find that a nonsingular $R$ at the horizon further requires 
\begin{equation}
\delta_3 \partial_y \delta_4 - \delta_4 \partial_y \delta_3 = 0\,,
\end{equation}
which implies that $\delta_4(r,y)$ should be $\delta_3(r,y)$ multiplied by an arbitrary function of $r$ at the horizon.{\footnote{In fact, if $\delta_4^2 \ne \delta_3 \delta_5$, both $\partial_t$ and $\partial_\phi$, and any of their linear combination are null Killing vectors at $r_h$. Such a degeneracy is associated with the singular nature at $r_h$ in this case.}} For later convenience, we define two functions $h_1(r)$ and $h_2(r)$ such that
\begin{equation}
\delta_4(r_h,y)=\frac{h_1(r_h)}{h_2(r_h)}\delta_3(r_h,y)\,,\qquad
\delta_5(r_h,y)=\left[\frac{h_1(r_h)}{h_2(r_h)}\right]^2\delta_3(r_h,y)\,.\label{constrain1}
\end{equation}
Note that the condition $\delta_4^2=\delta_3\delta_5$ is satisfied at $r_h$. In this case, the angular velocity on the horizon is unique and reads
\begin{equation}
\Omega=\frac{a}{2Mr_h}\frac{h_2(r_h)}{h_1(r_h)}\,,
\end{equation}
which is a constant.

The surface gravity would then be
\begin{equation}
\kappa = \frac{r_h - M}{r_h^2 + a^2} \frac{h_2(r_h)}{h_1(r_h)}\sqrt{\frac{\delta_2(r_h,y)}{\delta_3(r_h,y)}}\,.\label{surfacegravitykept} 
\end{equation}
To have a constant surface gravity on the horizon, i.e., the fulfillment of the zeroth law, the function $\delta_2(r,y)$ should be $\delta_3(r,y)$ multiplied by a function of $r$. We then choose
\begin{equation}
\delta_2(r_h, y) = \frac{\delta_3(r_h, y)}{h_2(r_h)^2}\,,
\label{c3}
\end{equation}
and the surface gravity \eqref{surfacegravitykept} is rewritten as
\begin{equation}
\kappa = \left(\frac{r_h - M}{r_h^2 + a^2}\right) \frac{1}{h_1(r_h)}\,.
\end{equation}
Thus there are only two possible $y$-dependent deformation functions $\delta_1(r_h,y)$ and $\delta_3(r_h,y)$ in this case.

After promoting $h_1(r_h)$ and $h_2(r_h)$ to $h_1(r_h,M,a)$ and $h_2(r_h,M,a)$, and comparing with the cases in the JP spacetime, i.e., Eqs.~\eqref{Omega} and \eqref{surfacegravityjp}, the consistency condition can be directly obtained by taking the results of JP spacetime we have discussed in Sec.~\ref{sec:consistency}, with the substitution $A_1\rightarrow h_1$, $A_2\rightarrow h_2$, and $A_5\rightarrow 1$.

In summary, starting from the general axisymmetric and stationary metric \eqref{PKmetric}, one can break the Carter symmetry by either introducing $r$-dependence in $\mathcal{B}_i(y)$, or adding $y$-dependence in $\mathcal{A}_i(r)$. In the first case, the thermodynamic consistency condition does not constrain the form of $\mathcal{B}_i(r,y)$. On the other hand, if one breaks the Carter symmetry by adding $y$-dependence to $\mathcal{A}_i(r)$ as specified in Eq.~\eqref{adelta123}, the regularity condition at the horizon first constrains $\delta_4(r,y)$ and $\delta_5(r,y)$ as in Eq.~\eqref{constrain1}. Then, the fulfillment of the zeroth law of thermodynamics constrains $\delta_2(r,y)$ as in Eq.~\eqref{c3}. The consistency condition of thermodynamics, i.e., the integrability of entropy, further constrains the free functions $h_1(r_h)$ and $h_2(r_h)$. The remaining deformation functions in the metric, i.e., $\delta_1(r,y)$ and $\delta_3(r,y)$, remain completely free from the thermodynamic consistency condition.

\section{Conclusions}
\label{sec:conclusion}

In this paper, we have investigated the thermodynamic consistency of parameterized non-Kerr black holes, focusing primarily on the JP spacetime and then extending the analysis to more general stationary and axisymmetric geometries. Our main objective has been to clarify how the integrability of black-hole entropy, as required by the first law of black-hole thermodynamics, constrains the deformation functions characterizing deviations from the Kerr geometry.

For the JP metric, we derived the integrability condition that the entropy must satisfy when the mass and angular momentum are identified with $E=M$ and $J=Ma$, respectively. We emphasized that the horizon radius is not an independent thermodynamic variable, but is related to $M$ and $a$ through the horizon condition. Taking this dependence into account is essential for obtaining the correct consistency condition. We then examined several classes of solutions and clarified the restrictions imposed on the deformation functions $A_1, A_2$, and $A_5$.

In particular, when the entropy is assumed to be a function of the Kerr horizon area $A_h$, thermodynamic consistency requires $A_1=A_2$ at the horizon and constrains the ratio $A_1/\sqrt{A_5}$ to be a function of $A_h$. The Bekenstein--Hawking area law is recovered as a special case, but the consistency condition does not, by itself, require this particular form of the entropy. More general entropy functions can also be compatible with the first law, provided that the deformation functions satisfy the corresponding constraints. We have thus shown that the existence of an integrable entropy and the validity of the area law are logically distinct requirements.

We have also reformulated the integrability condition so as to characterize its general local solution space. In this approach, one may choose two independent functions, which can be taken to be the entropy $S(M,a)$ and the deformation function $A_5$. The two consistency equations can then be solved algebraically for $A_1$ and $A_2$ at the horizon. This demonstrates that the integrability condition alone does not uniquely determine the entropy or the metric functions. Rather, once an entropy and the function $A_5$ are specified, the remaining deformation functions are constrained accordingly. The more restricted solutions obtained by prescribing particular functional forms for the deformation functions therefore constitute subclasses of this general solution space. We have also illustrated this freedom by constructing solutions with entropy that is not even a function of horizon area.

The important difference between the solutions of the consistency condition in Subsec.~\ref{subsec:bb} and in Sec.~\ref{generalsolutions} is as follows:
In the first approach, we take suitable forms of some of the functions $A_1, A_2$ and $A_5$, and then impose the consistency condition. This gives a strong constraint on the entropy. On the other hand, in the second approach, we just take two independent functions that characterize the solutions, i.e., the entropy and $A_5$. Here we do not have to impose any condition on the entropy for its existence. This is possible because we have two functional equations for four functions. Moreover, Eqs.~\eqref{pms} and \eqref{pas} together with \eqref{ndef} and \eqref{ddef} are algebraic equations which can be solved for $A_1$ and $A_2$.
Typically, extensions of black holes are considered by specifying the metric from some physical requirements like the absence of the singularity. In our example, this amounts to fixing the functions $A_1, A_2$ and/or $A_5$. However, in such a case, the consistency must be taken into account such that the entropy is well defined. See, for example, Refs.~\cite{Chen:2022xjk,Chen:2023wdg}. Unfortunately, this viewpoint is quite often unnoticed in the literature.
Our second approach is useful in clarifying the general structure of the consistency condition, but it may appear not to be so useful as the first approach, since an arbitrary entropy is allowed. However, depending on the choice of the entropy, the metric is then severely restricted.

Finally, we investigated whether thermodynamic consistency may be associated to some extent with the hidden symmetry corresponding to the existence of the Carter constant. We considered two ways of breaking the Carter symmetry in a general stationary and axisymmetric metric. Starting from the Kerr metric, when the symmetry is broken by introducing radial dependence into the functions $\mathcal{B}_i(y)$ in \eqref{kerr54}, the horizon angular velocity and surface gravity can remain identical to their Kerr values, and the entropy integrability condition does not constrain the corresponding deformation functions. In contrast, when angular dependence is introduced into the functions $\mathcal{A}_i(r)$ in Eq.~\eqref{adelta123}, regularity at the horizon first imposes relations among the deformation functions. Requiring the zeroth law, namely the constancy of the surface gravity on the horizon, yields further restrictions. The integrability of the entropy then places additional constraints on some, but not all, of the remaining functions characterizing the horizon geometry. These results show that the thermodynamic implications of breaking the Carter symmetry depend crucially on how the symmetry is broken.

Our analysis highlights an important point for the construction of parameterized black-hole spacetimes. Such geometries are often specified by imposing geometric or physical requirements, for example, the regularity of the horizon or the absence of curvature singularities. However, these requirements do not automatically guarantee that the resulting spacetime admits a well-defined black-hole entropy satisfying the first law. Thermodynamic consistency should therefore be regarded as an independent criterion in constructing and assessing non-Kerr black-hole geometries. In particular, when the metric functions are fixed by considerations other than thermodynamics, their compatibility with the integrability of the entropy must be checked separately.

The present work provides a systematic framework for performing this check in the JP spacetime and in a broader class of stationary and axisymmetric geometries. It would be interesting to apply this framework to other parameterized black-hole metrics, such as parameterizations of noncircular deformations{\footnote{Black holes with noncircular deformations usually have non-Killing horizons at which the notions of surface gravity are not constant and may not even be unique. The identification of the black-hole temperature in this case has to be carried out carefully \cite{DelPorro:2025hse}.}} \cite{Delaporte:2022acp,Fernandes:2023vux,Ghosh:2024arw,Babichev:2025szb}, and to investigate how additional physical requirements, such as field equations, regularity conditions, and observational constraints \cite{Chen:2025jay}, further restrict the thermodynamically consistent solution space. Such an analysis may help clarify which parameterized deviations from the Kerr geometry can represent physically viable black holes.

\acknowledgments

C.Y.C. is supported by the Special Postdoctoral Researcher (SPDR) Program at RIKEN and RIKEN Incentive Research Grant (Shoreikadai) 2025. The work of C.M.C. was supported by the National Science and Technology Council of the R.O.C. (Taiwan) under grants NSTC 115-2112-M-008-002.

\bibliographystyle{JHEP}
\bibliography{biblio.bib}

\end{document}